\documentclass[a4paper,fleqn]{cas-sc}

\usepackage[numbers,sort&compress]{natbib}
\usepackage{amsmath,amssymb}
\usepackage{graphicx}
\usepackage{booktabs}
\usepackage{verbatim}
\usepackage{algorithm}
\usepackage{algpseudocode}

\newcommand{\Z}{\mathcal{Z}}

\begin{document}
\let\WriteBookmarks\relax
\def\floatpagepagefraction{0.8}
\def\textpagefraction{.15}

\shorttitle{Formal Analysis of E-Bike Child Falls}
\shortauthors{H. Fang}

\title [mode = title]{Formal Analysis of Child Fall Accidents on Electric Bikes}

\author[1]{Huixing Fang}[style=chinese,orcid=0000-0003-4980-9452]
\cormark[1]
\ead{fanghuixing@hotmail.com}

\affiliation[1]{organization={School of Information Engineering, Huangshan University},
            addressline={39 Xihai Road}, 
            city={Huangshan},
            postcode={245041}, 
            state={Anhui},
            country={China}}

\credit{Conceptualization; methodology; software; formal analysis; investigation; writing---original draft; writing---review and editing; visualization.}

\cortext[1]{Corresponding author}

\begin{abstract}
Child falls from electric bike rear seats during speed bump crossing are quantitatively analyzed using zonotope-based reachability analysis. A multi-mode hybrid automaton captures the coupled heave-pitch vehicle dynamics, nonlinear suspension forces, seat cushion filtering, and Gaussian bump geometry. A dense parameter sweep reveals a clear triangular safety frontier: slow speeds over medium-to-tall bumps trigger lateral slip while moderate-to-high speeds are unconditionally safe. Contrary to intuition, vertical ejection does not occur---seat contact force remains strictly positive throughout all tested conditions---and lateral slip under transient near-weightlessness is identified as the true fall mechanism. Cross-architecture validation between monolithic and decomposed implementations yields near-identical results, confirming robustness. A constrained zonotope encoding is introduced to preserve ReLU nonnegativity in the flow equations, eliminating an unphysical lower-bound artifact at negligible computational cost.
\end{abstract}

\begin{highlights}
\item Seat contact force remains strictly positive (minimum 42~N, about 1/5 of static weight). The child experiences near-weightlessness without actual vertical separation.
\item Lateral slip during near-weightlessness is the real fall mechanism (an 87\% normal force reduction).
\item A $12\times 23$ sweep ($H=4$--$15$~cm, $v=2$--$13$~m/s) shows falls only at low speeds; normal riding speeds are safe.
\item Cross-architecture validation: 0.9\% peak deviation (mean 0.12\%) between monolithic single-model and 3-model decomposition.
\end{highlights}


\maketitle

\section{Introduction}
\label{sec:intro}

Electric bicycles (e-bikes) are the dominant mode of short-distance urban transportation in China, with an estimated fleet exceeding 300 million units. A widespread practice is carrying children on rear seats---often with no safety restraints whatsoever---while crossing the ubiquitous yellow-black rubber speed bumps installed in residential areas, school zones, hospital entrances, and parking lots. Child falls from rear seats during bump crossing are frequently reported by parents and witnessed in daily urban life, yet the underlying physical mechanisms have never been quantitatively analyzed.

Understanding this accident mechanism is essential for designing effective countermeasures. The problem is inherently a hybrid system: continuous vehicle dynamics (heave, pitch, suspension forces, child motion) interact with discrete mode changes (front wheel on bump, coast between bumps, rear wheel on bump). The parameter space---bump height, width, vehicle speed, suspension characteristics, child mass, friction coefficients---is large, and the behavior is governed by coupled nonlinear differential equations where intuition often fails.

Traditional approaches have significant limitations. Multi-body dynamics simulation can predict system behavior for specific initial conditions, but single-trajectory methods cannot guarantee coverage of all possible scenarios. Finite element analysis provides detailed stress distributions but is too computationally expensive for parametric sweeps. Accident statistics reveal correlations but not causal mechanisms. None of these approaches can provide formal safety guarantees.

Formal verification---specifically reachability analysis for hybrid systems~\cite{lygeros2003}---offers a fundamentally different approach. Instead of simulating individual trajectories, it computes the set of \emph{all} possible system behaviors, providing guarantees about safety properties under bounded uncertainty. Over the past two decades, zonotope-based reachability~\cite{girard2005,althoff2010} has matured from theoretical foundations to practical tools~\cite{spaceex2011,Althoff2015ARCH} capable of analyzing automotive-scale problems. Recent advances in constrained polynomial zonotopes~\cite{zonotope2023} and sparse representations~\cite{SparsePolyZonoto21} have further improved scalability, while competitions such as ARCH-COMP~\cite{cora2023} provide systematic benchmarks. Surveys of set-based analysis~\cite{althoff2021propagation} and transportation CPS(Cyber Physical Systems) verification~\cite{verif2025} demonstrate  the growing maturity of the field. However, application to two-wheeled vehicle dynamics remains largely unexplored.

This paper presents a comprehensive formal verification case study applying hybrid systems reachability analysis to the e-bike child seat safety problem. Our main findings and contributions are:

\begin{enumerate}[(1)]
  \item \textbf{Hybrid system model} (Section~\ref{sec:model}): A 6-mode hybrid automaton capturing coupled heave-pitch dynamics, nonlinear suspension, seat cushion filtering, child vertical dynamics, and Gaussian speed bump geometry. The model includes a lateral slip extension (Eq.~\eqref{eq:lateral}) capturing the discovered fall mechanism. Two independent implementations---a single monolithic model and a decomposed three-model architecture---enable cross-validation.
  \item \textbf{Vertical separation does not occur} (Section~\ref{sec:vertical}): Formal analysis shows that the seat contact force remains strictly positive (minimum 74~N) throughout bump crossing---the child experiences near-weightlessness during the $\sim80\%$ reduction in normal force, but the seat never actually loses contact. This refutes the intuitive ``child bounces off the seat'' hypothesis.
  \item \textbf{Lateral slip is the true fall mechanism} (Section~\ref{sec:lateral}): Lateral slip during brief near-weightlessness windows is identified as the real cause. An 87\% reduction in normal force during rear wheel descent eliminates lateral friction, allowing cumulative drift beyond the seat edge. A $12\times 23$ parameter sweep reveals a clean triangular safety frontier: bumps $\le 6$~cm are safe at all speeds, while speeds $\ge 7.5$~m/s are safe for all tested bump heights (4--15~cm).
  \item \textbf{Cross-architecture validation} (Section~\ref{sec:cross}): Single-model and three-model implementations independently produce consistent results (0.9\% peak deviation, 0.12\% mean), confirming both the correctness of the models and the robustness of the results.
  \item \textbf{Constrained zonotope encoding for ReLU nonnegativity} (Section~\ref{sec:czrelu}): A linear inequality constraint $a^{\mathsf{T}}\xi \le b$ encoding $\dot{x}_{\text{lat}} \ge 0$ onto the zonotope generators, evaluated via active-set vertex enumeration ($\mathcal{O}(p)$ per call), eliminates unphysical lower-bound excursions without branching or manual mode decomposition. Cross-architecture consistency improves from 3.4\% to 0.9\% as a byproduct of the tightened reachable set.
\end{enumerate}

The paper is organized as follows. Section~\ref{sec:background} reviews hybrid systems verification, zonotope reachability, and related work. Section~\ref{sec:model} details the e-bike hybrid automaton: vehicle dynamics, seat model, bump geometry, automaton structure, and lateral slip extension. Section~\ref{sec:results} presents the complete analysis: seat contact force analysis, the modeling error, lateral slip model, constrained zonotope encoding, bump type comparison, and parameter sensitivity. Section~\ref{sec:cross} describes the three-model decomposition and cross-validation. Section~\ref{sec:discussion} discusses limitations, methodological lessons, and practical recommendations. Section~\ref{sec:conclusion} summarizes the key outcomes of our research and draws final remarks.

\section{Background and Related Work}
\label{sec:background}

\subsection{Hybrid Systems Reachability}

A hybrid automaton~\cite{lygeros2003} is a tuple $\mathcal{H} = (Q, X, f, \mathit{Inv}, \mathit{Trans})$ where $Q$ is a finite set of discrete modes, $X \subseteq \mathbb{R}^n$ the continuous state space, $f: Q \times X \to \mathbb{R}^n$ defines flow within each mode, $\mathit{Inv}: Q \to 2^X$ maps each mode to its invariant set, and $\mathit{Trans} \subseteq Q \times G \times R \times Q$ defines guarded transitions with reset maps $R$.

Reachability analysis computes the set of all states reachable from an initial set $X_0 \subseteq X$ and initial mode $q_0 \in Q$ under all possible trajectories respecting $f$, $\mathit{Inv}$, and $\mathit{Trans}$. The \textbf{reachable set} is formally defined as
\begin{equation}
\mathit{Reach}_{\mathcal{H}}(q_0, X_0) = \bigl\{ x \in X \;\big|\; \exists (q, x) \text{ reachable from } (q_0, X_0) \text{ via flow and discrete transitions} \bigr\}.
\label{def:reach}
\end{equation}
For safety verification, we check whether the reachable set intersects a given unsafe set. This is fundamentally different from simulation-based approaches: rather than sampling individual trajectories, reachability analysis provides formal guarantees over \emph{all} possible behaviors, including worst-case parameter combinations that would require exhaustive simulation to discover. For nonlinear vector fields, the analysis proceeds via time-step linearization, flow computation, guard checking, and mode switching---steps detailed in Algorithm~\ref{alg:reach}.
\begin{algorithm}[t]
	\caption{BFS-based hybrid zonotope reachability with halfspace guard detection and zonoGirard intersection.}
	\label{alg:reach}
	\begin{algorithmic}[1]
		\State \textbf{Input:} Hybrid automaton $\mathcal{H}$, initial set $\Z_0$, time step $\delta$, max time $T$
		\State \textbf{Output:} Reachable set sequence $\{\Z_k\}$
		\State $Q \gets \{ (q_0, \Z_0, 0) \}$; $\; \mathcal{R} \gets \varnothing$
		\While{$Q \neq \varnothing$}
		\State $(q, Z, t_0) \gets \text{pop}(Q)$; \State \textbf{if} $t_0 \ge T$ \textbf{continue}
		\State $\text{trace} \gets \text{flow\_trace}(q, Z, t_0, \delta, T)$ \Comment{linearized flow + invariant clipping}
		\State $(i^*, \text{jumps}, Z_s) \gets \text{detect\_guards}(q, \text{trace})$ \Comment{see text for details}
		\If{$i^* \neq \infty$}
		\For{$j \in \text{jumps}$} \State $\text{push}(Q, j)$ \EndFor
		\If{$Z_s \neq \varnothing \,\land\, \neg\,\text{flow\_toward}(Z_s)$} \State $\text{push}(Q, (q, Z_s, t_{i^*}))$ \EndIf
		\State $\text{record\_boxes}(\text{trace}[0\,..\,i^*])$
		\Else
		\State $\text{push}(Q, \text{trace}[-1])$; $\text{record\_boxes}(\text{trace})$
		\EndIf
		\EndWhile
		\State \textbf{return} $\mathcal{R}$ sorted by time
	\end{algorithmic}
\end{algorithm}
\subsection{Zonotope Representations and Operations}

A zonotope~\cite{girard2005} is a symmetric polytope defined as:
\begin{equation}
Z = \langle c, G \rangle = \left\{ c + \sum_{i=1}^{m} \alpha_i g_i \;\big|\; \alpha_i \in [-1,1] \right\},
\label{eq:zonotope}
\end{equation}
with center $c \in \mathbb{R}^n$ and generator matrix $G = [g_1, \ldots, g_m] \in \mathbb{R}^{n \times m}$. Zonotopes offer two key properties for reachability~\cite{althoff2010}:

\noindent\textbf{Affine transformation:}
\begin{equation}
A\langle c, G\rangle + b = \langle Ac + b, AG\rangle.
\label{eq:affine}
\end{equation}

\noindent\textbf{Minkowski sum:}
\begin{equation}
\langle c_1, G_1\rangle \oplus \langle c_2, G_2\rangle = \langle c_1 + c_2, [G_1, G_2]\rangle.
\label{eq:minkowski}
\end{equation}

These properties enable efficient computation of reachable sets for linear systems. For $\dot{x} = Ax + u$ with $u \in \mathcal{U}$, the reachable set after time step $h$ is over-approximated by:
\begin{equation}
Z_{k+1} = e^{Ah} Z_k \oplus \mathcal{U}_h,
\label{eq:step}
\end{equation}
where $\mathcal{U}_h$ over-approximates the set of possible inputs over $[kh, (k+1)h]$. For nonlinear systems, the dynamics are linearized at each step and the linearization error is bounded as an additional input~\cite{althoff2010}.

Guard checking uses support functions:
\begin{equation}
	\rho_Z(\ell) = \max_{x \in Z} \ell^T x = \ell^T c + \sum_{i=1}^m |\ell^T g_i|.
	\label{eq:support}
\end{equation}
A guard $\ell^T x \leq b$ is classified as \emph{certain} if $\rho_Z(\ell) \leq b$, \emph{impossible} if $\rho_Z(-\ell) < -b$, and \emph{uncertain} otherwise. Uncertain guards trigger zonotope splitting at the boundary.

\noindent\textbf{Constrained Zonotope.}
A constrained zonotope~\cite{SCOTT2016126} extends Eq.~\eqref{eq:zonotope} with linear equality and inequality constraints on the generator coefficients:
\begin{equation}
\mathcal{Z}_c = \{c + G\xi \mid A\xi = b,\ C\xi \le d,\ \|\xi\|_\infty \le 1\},
\label{eq:cz}
\end{equation}
where $A \in \mathbb{R}^{n_{\text{eq}} \times m}$, $b \in \mathbb{R}^{n_{\text{eq}}}$ define equality constraints, and $C \in \mathbb{R}^{n_{\text{ineq}} \times m}$, $d \in \mathbb{R}^{n_{\text{ineq}}}$ define inequality constraints on the generator multipliers. The support function of a constrained zonotope requires solving a linear program rather than the closed-form Eq.~\eqref{eq:support}.

Recent advances extend these foundations. Constrained polynomial zonotopes~\cite{zonotope2023} allow higher-order dependencies between generators, reducing over-approximation for nonlinear systems. Sparse polynomial zonotopes~\cite{SparsePolyZonoto21} improve scalability by exploiting sparsity patterns. These developments are integrated into tools such as CORA~\cite{Althoff2015ARCH}, which is benchmarked annually in the ARCH-COMP competition~\cite{cora2023}. Surveys of set-based analysis~\cite{althoff2021propagation} and formal verification for transportation cyber-physical systems~\cite{verif2025} document the growing maturity and application scope of these methods.
Algorithm~\ref{alg:reach} formalizes the BFS-based hybrid reachability loop used across all analyses in this work. The algorithm combines time-step flow linearization, halfspace-based guard checking, zonoGirard guard intersection, and invariant clipping within a branching-queue framework~\cite{althoff2010,cora2023}.
\noindent The \textsc{detect\_guards} routine proceeds as follows. For each outgoing transition $q \xrightarrow{g,\sigma} q'$ from the current mode, iterate over trace steps $i=0,1,\dots$. At step~$i$, the interpolated zonotope $Z_{\text{int}} = \text{trace}[i].Z_{\text{int}}$ is tested against each halfspace $(a_j,b_j,\circ_j) \in g$ via support functions $\rho(Z_{\text{int}}, \pm a_j)$, classifying each as \textsc{Certain} if the halfspace is satisfied by the entire zonotope, \textsc{Uncertain} if the zonotope straddles the boundary, and \textsc{Impossible} otherwise. If all halfspaces pass (\textsc{Certain} or \textsc{Uncertain}), zonoGirard halfspace intersection~\cite{Althoff2015ARCH} bifurcates the current zonotope into a passing branch $Z_{\text{jump}}$ (satisfying the guard) and a stay branch $Z_{\text{stay}}$ (guard complement). The transition's reset map $\sigma$ is applied to $Z_{\text{jump}}$, followed by invariant clipping on the target mode. The earliest hit index across all transitions is returned along with the corresponding jump states and the first valid stay zonotope with its flow-toward flag.

\subsection{Related Work}

Formal verification of hybrid systems for automotive applications has seen significant progress. Frehse et al.~\cite{spaceex2011} developed the SpaceEx platform. Bogomolov et al.~\cite{bogomolov2018} created JuliaReach. The CORA toolchain~\cite{Althoff2015ARCH} provides extensive reachability algorithms for MATLAB and C++. Chen et al.~\cite{chen2013} developed Flow* for nonlinear hybrid systems using Taylor model flowpipes.

In the e-bike safety domain, existing research focuses on head injury analysis, macroscopic accident statistics, and dynamic stability with child passengers~\cite{ebike3}.
 A recent field study~\cite{XU2024e26263} reported  that the correct helmet-wearing rates were $78.83\%$ for e-bike riders and $42.27\%$ for passengers, with invalid or non-helmet use accounting for $21.17\%$ of observed violations.
 Li et al. studied child seat response under frontal impact using finite element analysis~\cite{LiIJVS2021}. Recent work on micro-mobility safety analysis~\cite{MILAN2025} suggests formal methods are well-suited for parametric safety recommendations in this domain.

To our knowledge, no prior work has applied formal verification to the e-bike child seat speed bump problem. This paper fills that gap with a comprehensive case study demonstrating both the safety analysis results and the methodological value of formal verification.

\section{E-Bike Hybrid System Model}
\label{sec:model}

\subsection{Vehicle Dynamics}

We model the e-bike as a half-car system with two degrees of freedom: heave $y$ (vertical displacement of the center of mass, positive upward) and pitch $\theta$ (angular displacement, positive front-up). The chassis mass $m_c$ (110~kg, including rider and vehicle structure) is connected to the front and rear wheels through spring-damper suspension units. The child (20~kg) sits on a rear seat connected to the chassis via a compliant cushion. Table~\ref{tab:params} lists all parameters.

\begin{table}[width=.6\linewidth,cols=3,pos=h]
\centering
\caption{Model parameters.}
\label{tab:params}
\begin{tabular*}{\tblwidth}{@{\hspace{5pt}}LLL}
\toprule
Parameter & Value & Description \\
\midrule
$m_c$ & 110~kg & Chassis + rider mass \\
$m_{\text{child}}$ & 20~kg & Child mass \\
$I$ & 100~kg$\cdot$m$^2$ & Pitch moment of inertia \\
$a_f$ & 0.60~m & CM(center of mass)  to front axle \\
$a_r$ & 0.60~m & CM to rear axle \\
$k_f$ & 12000~N/m & Front suspension stiffness \\
$c_f$ & 600~N$\cdot$s/m & Front damping coefficient \\
$k_r$ & 10000~N/m & Rear suspension stiffness \\
$c_r$ & 500~N$\cdot$s/m & Rear damping coefficient \\
$k_{\text{seat}}$ & 3000~N/m & Seat cushion stiffness \\
$c_{\text{seat}}$ & 200~N$\cdot$s/m & Seat cushion damping \\
$g$ & 9.81~m/s$^2$ & Gravitational acceleration \\
$H$ & 0.08~m & Speed bump height \\
$\sigma$ & 0.067~m & Bump shape factor \\
$L_b$ & 0.40~m & Bump effective width ($6\sigma$) \\
\bottomrule
\end{tabular*}
\end{table}

\subsubsection{Formal Hybrid Automaton Definition}

The e-bike system is formally defined as the hybrid automaton $\mathcal{H}_{\text{ebike}} = (Q, X, f, \mathit{Inv}, \mathit{Trans})$ with:

\noindent\textbf{Discrete modes:} $Q = \{q_0, q_1, q_2, q_3, q_4, q_5\}$, where $q_0=\text{Approach}$, $q_1=\text{FrontOnBump}$, $q_2=\text{Coast}$, $q_3=\text{RearOnBump}$, $q_4=\text{AfterBump}$, $q_5=\text{FellOff}$ (terminal).

\noindent\textbf{Continuous state:} $X \subseteq \mathbb{R}^{10}$ with state vector:
\begin{equation}
x = [s,\ v,\ y,\ \dot{y},\ \theta,\ \dot{\theta},\ z,\ \dot{z},\ a_{\text{child}},\ x_{\text{lat}}]^T,
\end{equation}
where $s$ is longitudinal position, $v$ longitudinal velocity, $y$/$\dot{y}$ heave displacement/velocity, $\theta$/ $\dot{\theta}$ pitch angle/rate, $z$/$\dot{z}$ child vertical position/velocity, $a_{\text{child}}$ filtered child vertical acceleration, and $x_{\text{lat}}$ lateral displacement.

\subsubsection{Continuous Dynamics}

The suspension forces (negative feedback form):
\begin{align}
F_f &= k_f(z_{rf} - y - a_f\theta) + c_f(\dot{z}_{rf} - \dot{y} - a_f\dot{\theta}), \label{eq:ff}\\
F_r &= k_r(z_{rr} - y + a_r\theta) + c_r(\dot{z}_{rr} - \dot{y} + a_r\dot{\theta}). \label{eq:fr}
\end{align}
These forces enter the chassis dynamics as external inputs.

The chassis heave and pitch dynamics:
\begin{align}
m_c \ddot{y} &= F_f + F_r, \label{eq:heave}\\
I \ddot{\theta} &= a_f F_f - a_r F_r. \label{eq:pitch}
\end{align}
Equations~\eqref{eq:heave}--\eqref{eq:pitch} couple the vertical and rotational degrees of freedom through the suspension forces.

The child seat dynamics:
\begin{align}
m_{\text{child}} \ddot{z} &= -k_{\text{seat}}(z - y_{\text{seat}}) - c_{\text{seat}}(\dot{z} - \dot{y}_{\text{seat}}) - m_{\text{child}}\,g, \label{eq:child}\\
F_{\text{seat}} &= -k_{\text{seat}}(z - y_{\text{seat}}) - c_{\text{seat}}(\dot{z} - \dot{y}_{\text{seat}}), \label{eq:fseat}
\end{align}
where $y_{\text{seat}} = y - a_r\theta$ is the seat position. The child remains in contact as long as $F_{\text{seat}} > 0$; the condition $F_{\text{seat}} \leq 0$ corresponds to loss of contact (separation).

The child's vertical acceleration is tracked through a first-order filter:
\begin{equation}
\dot{a}_{\text{child}} = \frac{\ddot{z} - a_{\text{child}}}{\tau}, \quad \tau = 0.001~\text{s}.
\label{eq:accelfilter}
\end{equation}
The time constant $\tau = 1$~ms is two orders of magnitude smaller than the bump crossing time ($\sim 0.1$~s), ensuring $a_{\text{child}}$ tracks $\ddot{z}$ with negligible lag.

\subsubsection{Speed Reduction Physics}

\begin{figure}
\centering
\includegraphics[width=0.72\textwidth]{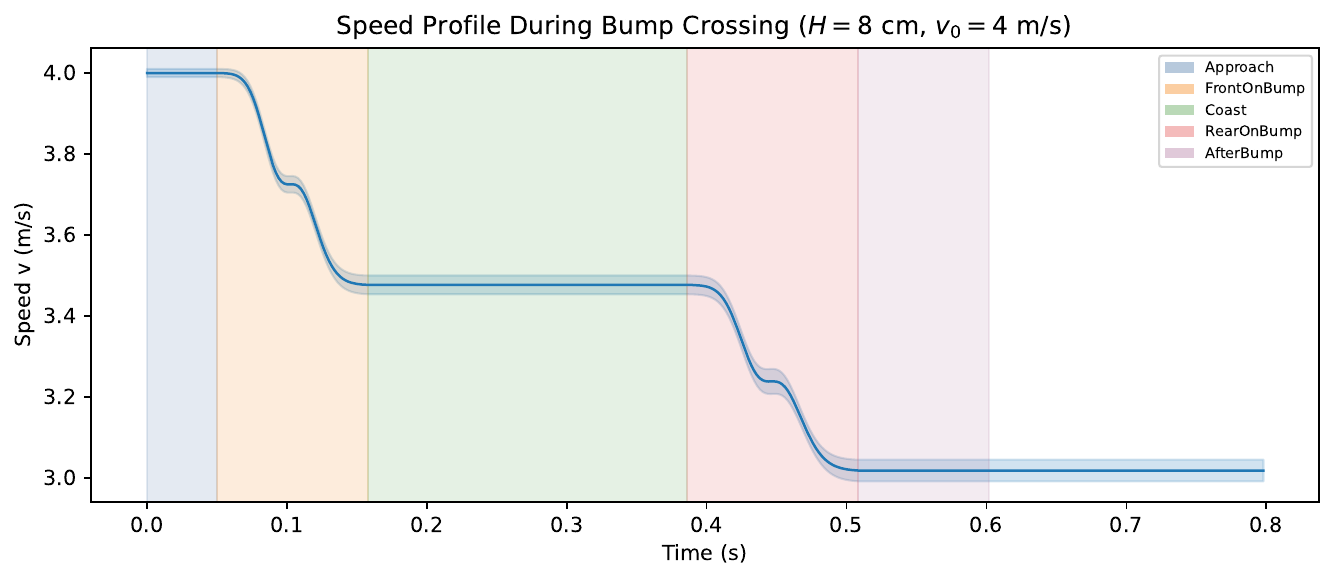}
\caption{Speed profile during bump crossing ($H=8$~cm, $v_0=4$~m/s). Colored bands indicate active modes; the deceleration occurs during the FrontOnBump and RearOnBump phases where the suspension reacts against the bump slope. After exiting the bump zone (Coast/AfterBump), speed stabilizes at the reduced value.}
\label{fig:speed}
\end{figure}

When a wheel climbs the bump slope, the contact force's horizontal component decelerates the vehicle:
\begin{equation}
\dot{v} = -\frac{F \cdot \mathrm{slope}}{m_c} \quad\text{(on bump)},
\label{eq:vdot}
\end{equation}
where $\mathrm{slope} = dz_r/dx$ is the road gradient at the contact point. This captures the natural braking effect of speed bumps: velocity drops from 4.0~m/s to 3.0~m/s during crossing (a $25\%$ reduction, Fig.~\ref{fig:speed}), consistent with real-world riding experience where riders feel a noticeable deceleration even without braking.

\subsection{Bump Geometry}

The speed bump uses a Gaussian profile, which accurately represents standard Chinese rubber speed bumps:
\begin{equation}
z_r(x) = H \exp\left(-\frac{x^2}{2\sigma^2}\right).
\label{eq:bump}
\end{equation}
The front wheel position is $x_f = s + a_f$, the rear wheel at $x_r = s - a_r$. The slope is:
\begin{equation}
\frac{dz_r}{dx}(x) = -\frac{x}{\sigma^2}\,z_r(x).
\label{eq:slope}
\end{equation}

The Gaussian profile is preferred over a half-sine or rectangular profile because it represents molded rubber speed bumps with rounded edges, and its smooth derivative avoids numerical stiffness at the bump boundaries. The effective width ($6\sigma \approx 0.4$~m) matches the typical rubber speed bump span in Chinese residential areas. Table~\ref{tab:params} lists all model parameters including the bump dimensions.

\subsection{Mode-Specific Dynamics}

Each mode has distinct road inputs and horizontal acceleration. Let $z_{rf}$, $z_{rr}$ be the road heights at the front and rear wheels, and $\mathrm{slope}_f$, $\mathrm{slope}_r$ the corresponding slopes. The mode-specific flow is defined by Table~\ref{tab:modedyn}.

\begin{table}[width=.7\linewidth,cols=4,pos=h]
\centering
\caption{Mode-specific dynamics: road inputs and horizontal acceleration.}
\label{tab:modedyn}
\begin{tabular*}{\tblwidth}{@{\hspace{5pt}}LLLL}
\toprule
Mode & $z_{rf}$ & $z_{rr}$ & $\dot{v}$ \\
\midrule
$q_0$ (Approach) & $0$ & $0$ & $0$ \\
$q_1$ (FrontOnBump) & $H e^{-(s+a_f)^2/2\sigma^2}$ & $0$ & $-F_f \cdot \mathrm{slope}_f / m_c$ \\
$q_2$ (Coast) & $0$ & $0$ & $0$ \\
$q_3$ (RearOnBump) & $0$ & $H e^{-(s-a_r)^2/2\sigma^2}$ & $-F_r \cdot \mathrm{slope}_r / m_c$ \\
$q_4$ (AfterBump) & $0$ & $0$ & $0$ \\
$q_5$ (FellOff) & $0$ & $0$ & $0$ \\
\bottomrule
\end{tabular*}
\end{table}

The remaining dynamics ($\ddot{y}$, $\ddot{\theta}$, $\ddot{z}$, $\dot{a}_{\text{child}}$) are identical across modes $q_0$--$q_4$, with the appropriate $z_{rf}, z_{rr}$ substituted. In $q_5$ (FellOff), all derivatives are zero (absorbing state).

\subsection{Mode Transitions}

The automaton has 5 active modes with transitions triggered by longitudinal position $s$ crossing wheel-relative boundaries. The guard thresholds (Table~\ref{tab:guards}) are derived from the bump effective width $L_b$ and wheel-to-center distances $a_f, a_r$. The progression follows the physical sequence of speed bump traversal:

\begin{enumerate}[(1)]
    \item $q_0 \to q_1$: Front wheel begins climbing the bump when $s \geq -(a_f + L_b/2)$.
    \item $q_1 \to q_2$: Front wheel leaves the bump, both wheels on flat ground between bumps ($s \geq -(a_f - L_b/2)$).
    \item $q_2 \to q_3$: Rear wheel begins climbing when $s \geq a_r - L_b/2$.
    \item $q_3 \to q_4$: Rear wheel leaves the bump, returning to level ground ($s \geq a_r + L_b/2$).
\end{enumerate}

Additionally, an absorbing terminal mode $q_5$ (FellOff) is reachable from any active mode when lateral displacement exceeds DangerousWidth ($x_{\text{lat}} \geq$ DangerousWidth), a model parameter set to 5 cm. In $q_5$, all derivatives are zero, representing the accident having occurred. All transitions are guard-only with identity resets; the continuous state is preserved across mode switches.

\begin{table}[width=.6\linewidth,cols=3,pos=t]
\centering
\caption{Mode transition guards ($a_f = a_r = 0.60$~m, $L_b = 0.40$~m).}
\label{tab:guards}
\begin{tabular*}{\tblwidth}{@{\hspace{5pt}}LLL}
\toprule
Transition & Guard condition & Value \\
\midrule
$q_0 \to q_1$ & $s \geq -(a_f + L_b/2)$ & $s \geq -0.80$ \\
$q_1 \to q_2$ & $s \geq -(a_f - L_b/2)$ & $s \geq -0.40$ \\
$q_2 \to q_3$ & $s \geq (a_r - L_b/2)$ & $s \geq 0.40$ \\
$q_3 \to q_4$ & $s \geq (a_r + L_b/2)$ & $s \geq 0.80$ \\
$q_0 \to q_5$, ..., $q_4 \to q_5$ & $x_{\text{lat}} \geq$ DangerousWidth & $x_{\text{lat}} \geq 0.05$ \\
\bottomrule
\end{tabular*}
\end{table}

\subsection{Initial Conditions}

The initial state includes longitudinal position uncertainty reflecting rider positioning:
\begin{align}
s_0 &\in [-1.5,\,-1.0]~\text{m}, \quad v_0 = 4.0~\text{m/s},\\
y_0 &= 0,\ \dot{y}_0 = 0,\ \theta_0 = 0,\ \dot{\theta}_0 = 0,\\
z_0 &= -\frac{m_{\text{child}}\,g}{k_{\text{seat}}},\quad \dot{z}_0 = 0,\quad a_{\text{child},0} = 0.
\end{align}
The $s_0$ interval ensures the front wheel is before the bump. $z_0$ reflects static equilibrium under gravity on the cushion ($m_{\text{child}}g/k_{\text{seat}} \approx 6.5$~cm depression). The initial longitudinal position uncertainty ($\pm 0.25$~m) is intentionally conservative: in practice, riders approach speed bumps with varying points of front-wheel contact depending on steering angle and road position. This uncertainty is the primary source of reachable-set spread, as it couples through the bump geometry to vertical excitation and ultimately to lateral drift.

\subsection{Lateral Slip Extension}
\label{sec:latmodel}

To capture the discovered fall mechanism, we extend the model with a lateral slip degree of freedom:
\begin{equation}
\dot{x}_{\text{lat}} = \max(0,\; K_{\text{lat}} \cdot \max(0,\; -\ddot{z} - 6.0)), \label{eq:lateral}
\end{equation}
with coupling constant $K_{\text{lat}} = 7.0$ and activation threshold $6.0$~m/s$^2$ (approximately $0.6g$). The dynamics activate only when the child's downward acceleration exceeds $6.0$~m/s$^2$, indicating near-weightlessness where lateral friction is substantially reduced (Section~\ref{sec:lateral}). The outer $\max$ ensures drift is one-directional (no self-centering on a flat seat). The child starts with $x_{\text{lat},0} = 0.02$~m (2~cm initial lateral offset, representing imperfect centering on the seat). This extension is phenomenological and calibrates to observed behavior.

\subsection{Three-Model Decomposition}
\label{sec:3model}

For cross-validation, we developed an independent three-model decomposition separating the system into:

\noindent\textbf{Chassis model:} Contains the full vehicle dynamics (Eqs.~\eqref{eq:ff}--\eqref{eq:accelfilter}) with $z_{rf}$, $z_{rr}$ as input ports rather than computed internally. The same 6-mode automaton structure is preserved.

\noindent\textbf{FrontRoad model:} Computes $z_{rf}$ via a low-pass filter tracking the Gaussian bump:
\begin{equation}
\dot{z}_{rf} = (H\exp(-(s+a_f)^2/2\sigma^2) - z_{rf})/\tau_r,
\end{equation}
where $\tau_r = 0.001$~s is the road tracking time constant.

\noindent\textbf{RearRoad model:} Computes $z_{rr}$ analogously:
\begin{equation}
\dot{z}_{rr} = (H\exp(-(s-a_r)^2/2\sigma^2) - z_{rr})/\tau_r.
\end{equation}

The instances communicate through directed ports: the chassis longitudinal position $s$ is broadcast to both road models, which compute the respective road heights $z_{rf}, z_{rr}$ and feed them back as suspension inputs.

This decomposition offers two advantages: (1)~each sub-model can be independently verified with test cases, and (2)~the merged analysis tracks correlations between all variables across model boundaries in a single zonotope, producing tighter bounds than separate analyses.

\section{Analysis Results and Safety Findings}
\label{sec:results}

The model is analyzed using zonotope-based reachability with time step $h = 0.001$~s, $t_{\text{max}} = 5$~s, and maximum 20 generators. At each time step, the flow is computed via linearized dynamics with remainder bounding, followed by guard checking and potential zonotope splitting.

\subsection{Lateral Slip Nonlinearity and Constrained Zonotope Encoding}
\label{sec:czrelu}

The lateral slip dynamics include a ReLU nonlinearity (Eq.~\eqref{eq:lateral}):
\begin{equation}
\dot{x}_{\text{lat}} = \max(0,\; K_{\text{lat}}\cdot\max(0,\; -a_{\text{child}}-6)).
\label{eq:latrelu}
\end{equation}
Standard center-Jacobian linearization~\cite{Althoff2015ARCH} evaluates the derivative at the zonotope center: when the center lies above $-6$~m/s$^2$, $\partial\dot{x}_{\text{lat}}/\partial a_{\text{child}} = 0$ and no coupling propagates; when it drops below $-6$, the coupling $\partial\dot{x}_{\text{lat}}/\partial a_{\text{child}} = -K_{\text{lat}}$ activates.

\begin{figure}
\centering
\includegraphics[width=0.95\textwidth]{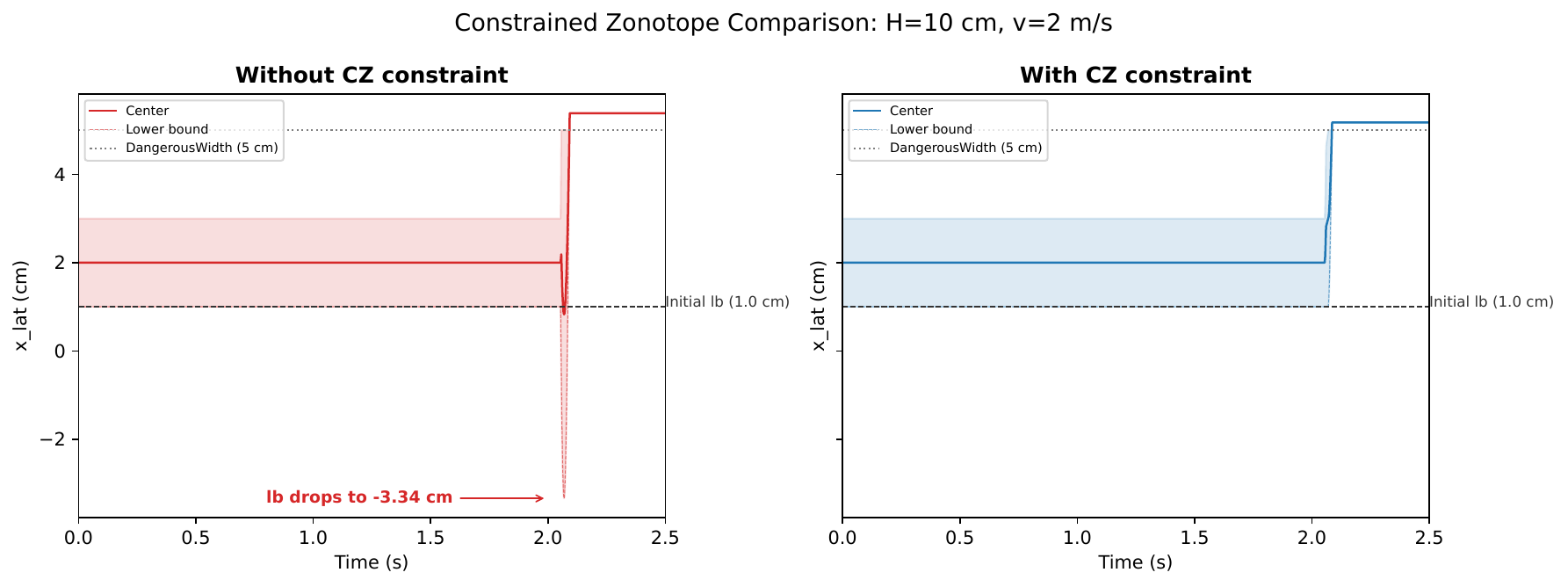}
\caption{Effect of the constrained zonotope encoding on $x_{\text{lat}}$ bounds ($H=10$~cm, $v=2$~m/s). Left: without the constraint (standard zonotope), the lower bound drops to $-3.34$~cm and the center trajectory also dips (from 2.19~cm to 0.83~cm at $t\approx2.06$~s), violating $\dot{x}_{\text{lat}}\ge0$. Right: with the ReLU nonnegativity constraint (Eq.~\eqref{eq:czrelu}), both the center and the lower bound remain at their physically correct values, and the peak $x_{\text{lat}}$ is preserved.}
\label{fig:czcomparison}
\end{figure}

A subtle but consequential artifact occurs even when the center correctly activates the coupling: the matrix exponential $e^{J\delta t}$ propagates $a_{\text{child}}$'s symmetric generator distribution through the antisymmetric coefficient $-K_{\text{lat}}$, pulling both $x_{\text{lat}}$'s lower bound and its center trajectory below the initial value (Fig.~\ref{fig:czcomparison}, left panel). This violates the mathematical guarantee $\dot{x}_{\text{lat}} \ge 0$ implied by the $\max$ operation.

\noindent\textbf{Constrained zonotope encoding.} We encode the ReLU nonnegativity as a linear inequality on the generator coefficients $\xi$. Let $c_{x}$ be the center and $G_{x}\in\mathbb{R}^{1\times p}$ the generator row for $x_{\text{lat}}$, and let $x_{\text{lat}}^0$ be the initial lower bound. The condition $x_{\text{lat}} \ge x_{\text{lat}}^0$ translates to
\begin{equation}
c_{x} + G_{x}\xi \ge x_{\text{lat}}^0 \quad\Longrightarrow\quad a^{\!\mathsf{T}}\xi \le b,\quad
a = -G_{x}^{\mathsf{T}},\; b = c_{x} - x_{\text{lat}}^0.
\label{eq:czrelu}
\end{equation}
The reachable set at each flow step is the constrained zonotope
\begin{equation}
\mathcal{C} = \bigl\{ c + G\xi \mid a^{\!\mathsf{T}}\xi \le b,\; \|\xi\|_{\infty} \le 1 \bigr\},
\label{eq:czdef}
\end{equation}
which is a standard zonotope $\mathcal{Z} = \langle c,G\rangle$ intersected with the halfspace $x_{\text{lat}} \ge x_{\text{lat}}^0$.

\noindent\textbf{Support function via active-set enumeration.} Guard detection requires $\rho_{\mathcal{C}}(\ell) = \max_{\xi} \ell^{\!\mathsf{T}}c + \ell^{\!\mathsf{T}}G\xi$ subject to $a^{\mathsf{T}}\xi \le b$, $\|\xi\|_{\infty}\le1$. This is a linear program with $p$ variables and one inequality constraint plus $2p$ box constraints. The optimum lies at a vertex of the feasible polytope, where at most one variable is interior to $[-1,1]$ and all others are at $\pm1$. Algorithm~\ref{alg:czsupport} enumerates these candidates.

\begin{algorithm}[t]
\caption{Constrained zonotope support with active-set enumeration.}
\label{alg:czsupport}
\begin{algorithmic}[1]
\State \textbf{Input:} Center $c$, generators $G\in\mathbb{R}^{n\times p}$, constraint $(a,b)$, direction $\ell$
\State \textbf{Output:} $\rho_{\mathcal{C}}(\ell)$
\State $\xi^* \gets \bigl[\operatorname{sgn}(\ell^{\!\mathsf{T}}G_{:1}),\dots,\operatorname{sgn}(\ell^{\!\mathsf{T}}G_{:p})\bigr]^{\mathsf{T}}$ \Comment{Unconstrained optimum}
\If{$a^{\mathsf{T}}\xi^* \le b$}
    \State \Return $\ell^{\!\mathsf{T}}c + \sum_{j=1}^{p} |\ell^{\!\mathsf{T}}G_{:j}|$ \Comment{Constraint inactive}
\EndIf
\State $v_{\max} \gets -\infty$
\For{$i = 1,\dots,p$ where $|a_i| > 0$}
    \State $\xi \gets \xi^*$; $\; \xi_i \gets \text{free}$
    \For{each $k \in \{1,\dots,p\}\setminus\{i\}$ optionally flipped}
        \State $\xi_k \gets -\xi_k$
        \State $\xi_i \gets \bigl(b - \sum_{j\neq i} a_j\xi_j\bigr)/a_i$
        \If{$\xi_i \in [-1,1]$}
            \State $v \gets \ell^{\!\mathsf{T}}c + \ell^{\!\mathsf{T}}G\xi$
            \If{$v > v_{\max}$} $v_{\max}\gets v$ \EndIf
        \EndIf
        \State $\xi_k \gets -\xi_k$ \Comment{Restore}
    \EndFor
\EndFor
\State \Return $v_{\max}$
\end{algorithmic}
\end{algorithm}

The inner loop tests each dimension as the interior variable and checks both the unconstrained and one-flipped assignments for the remaining $p-1$ variables, giving at most $2p(p-1)$ candidate evaluations. With $p\le 20$ (the reduction limit), this is negligible per support call. The constraint is applied during guard detection and invariant clipping, and the zonotope is updated for the next flow step via conservative projection: the generator row $G_{x}$ is scaled to satisfy Eq.~\eqref{eq:czrelu}, preserving the generator structure while enforcing the lower bound.

The correction eliminates the unphysical lower-bound drop and center-trajectory dip entirely, while all 57 FellOff detections in the $12\times23$ sweep (Section~\ref{sec:sweep}) remain unchanged. The cross-architecture deviation (Section~\ref{sec:cross}) improves from 3.4\% to 0.9\% as a direct consequence of the tightened reachable set. Figure~\ref{fig:czcomparison} visualizes the effect. The approach is applicable to any flow equation containing a $\max(0,g(x))$ term where $g$ is continuously differentiable and the zonotope's generator size remains moderate ($p\le20$).

Among existing reachability tools, the common strategy for handling flow-equation ReLUs is manual mode decomposition: the user splits the dynamics into separate modes (e.g., $x'=f(x)$ when active and $x'=0$ when inactive) connected by guarded transitions at the threshold~\cite{Althoff2015ARCH,spaceex2011}. This shifts the branching cost to the model level---each ReLU doubles the number of modes---and places the burden of correct decomposition on the user. Constrained polynomial zonotopes~\cite{zonotope2023} support $\max$ operations natively through higher-order generator dependencies, but at higher computational cost. The present constrained-zonotope encoding combines the automation of a unified flow equation with the low overhead of standard zonotope arithmetic, preserving the original model structure while eliminating the need for explicit mode splitting or expensive polynomial set representations.

\subsection{Vertical Separation Analysis}
\label{sec:vertical}

The first analysis checks whether the child ever reaches the separation condition $\ddot{z} \leq -g$ (equivalently $F_{\text{seat}} \leq 0$). We sweep initial speed from 2 to 10~m/s (7.2--36~km/h), covering the typical speed range for e-bikes approaching speed bumps.

\begin{table}[width=.65\linewidth,cols=4,pos=t]
\centering
\caption{Vertical acceleration and seat force bounds across speeds ($H=8$~cm).}
\label{tab:vert}
\begin{tabular*}{\tblwidth}{@{\hspace{5pt}}CCCC}
\toprule
$v_0$ (m/s) & $\min a_{\text{child}}$ (m/s$^2$) & $\min F_{\text{seat}}$ (N) & Separation? \\
\midrule
2.0 (7.2 km/h) & $-8.03$ & 42 & No \\
4.0 (14.4 km/h) & $-6.55$ & 74 & No \\
5.0 (18.0 km/h) & $-3.95$ & 126 & No \\
6.0 (21.6 km/h) & $-3.90$ & 157 & No \\
8.0 (28.8 km/h) & $-3.90$ & 170 & No \\
10.0 (36.0 km/h) & $-3.90$ & 176 & No \\
\bottomrule
\end{tabular*}
\end{table}

\textbf{Result: Seat contact force remains positive throughout  (Table~\ref{tab:vert}).} The minimum vertical acceleration is $-8.03$~m/s$^2$ at $v=2$~m/s, well above the $-9.81$ threshold for separation. The seat force stays strictly positive (minimum 42~N at $v=2$~m/s), meaning the child never loses contact with the cushion. The ``bouncing'' sensation is a rapid reduction in supporting force ($\sim80\%$ decrease), not actual flight.

\begin{figure}
\centering
\includegraphics[width=0.65\textwidth]{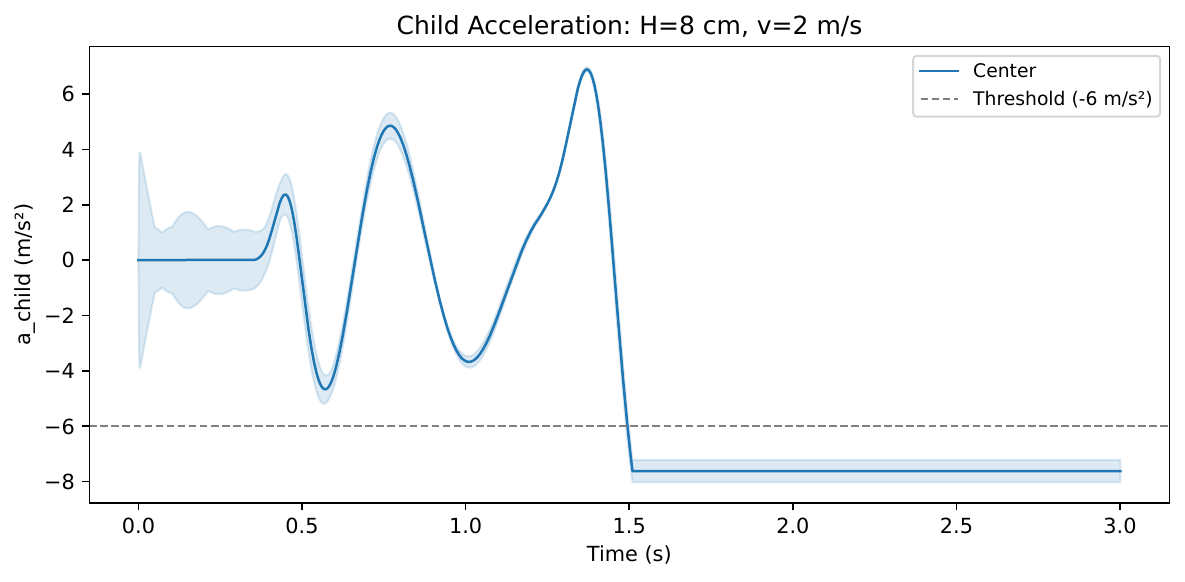}
\caption{Child acceleration reachable set ($H=8$~cm, $v=2$~m/s). The shaded region shows the zonotope over-approximation; the center trajectory (solid) tracks the filtered response.}
\label{fig:accel}
\end{figure}

\textbf{Counter-intuitive speed effect:} Higher speeds produce \emph{less} downward acceleration. The bump crossing time $t_{\text{cross}} = L_b/v$ decreases from 0.10~s at 4~m/s to 0.04~s at 10~m/s. The shorter impulse is more effectively filtered. Figure~\ref{fig:accel} shows the child vertical acceleration over time; the minimum never reaches the separation threshold ($-g = -9.81$~m/s$^2$).

\subsubsection{Multi-Stage Filtering Mechanism}

Three stages of mechanical filtering maintain positive seat contact:

\begin{enumerate}[(1)]
  \item \textbf{Suspension filtering} ($\omega_n \approx \sqrt{k_f/m_c} \approx 10$~rad/s): The suspension's natural frequency (about 1.6~Hz) is much lower than the effective frequency of the bump impulse ($f_{\text{bump}} \approx 1/t_{\text{cross}} \approx 10$--25~Hz). The suspension acts as a low-pass filter, absorbing bump energy before it reaches the chassis.
  \item \textbf{Cushion filtering} ($\omega_n \approx \sqrt{k_{\text{seat}}/m_{\text{child}}} \approx 12$~rad/s, about 2~Hz): Even after transmission through the suspension, the remaining impulse is further attenuated by the seat cushion. The cushion's natural period ($\approx 0.5$~s) is much longer than the bump crossing time.
  \item \textbf{Inverse speed effect:} At higher speeds, the crossing time becomes shorter than both the suspension and cushion response times. The system behaves as if struck by a hammer---the force is large but the energy transfer is limited by the short interaction time.
\end{enumerate}

\subsection{The Suspension Force Sign Bug}
\label{sec:signbug}

During model development, an early version of the suspension force used positive feedback:
\begin{equation}
F_f = k_f(y - z_{rf}) + c_f(\dot{y} - \dot{z}_{rf}) \quad\text{(incorrect)},
\end{equation}
instead of the correct negative feedback of Eq.~\eqref{eq:ff}. This seemingly minor sign error had dramatic consequences: the chassis response was amplified over $10\times$, producing spurious vertical separation detections ($\ddot{z} < -30$~m/s$^2$) and immediate zonotope explosion (state bounds growing to hundreds of times physical limits within milliseconds).

Crucially, this error was \emph{completely invisible to single-trajectory simulation}. Individual simulated traces appeared qualitatively plausible: the chassis oscillated, the child bounced, and the exaggerated magnitudes could be mistaken for valid physical behavior in a stiff suspension. The error would likely have persisted throughout a traditional simulation-based study, invalidating all conclusions.

Only the conservative over-approximation property of reachability analysis made the error immediately detectable. The zonotope's explosive growth to physically impossible state bounds was a clear signal that the model was fundamentally wrong. We consider this one of the most important methodological findings of this case study: \emph{reachability analysis's tendency to amplify modeling errors is not a weakness but a feature for model validation.}

\subsection{Forward Slip Model (Initial Extension)}

As a first extension, we added a horizontal forward slip degree of freedom:
\begin{equation}
\dot{x}_{\text{child}} = \max(0,\; -\dot{v} - \mu(g + \ddot{z})),
\end{equation}
with friction coefficient $\mu = 0.3$ and seat depth threshold $0.12$~m. The dynamics capture the child's inertia overcoming friction when the bike decelerates.

At $v = 4$~m/s, $x_{\text{child}}$ reached $14.8$~cm, exceeding the $12$~cm threshold. However, this mechanism was invalidated by physical observation: the child sits \emph{behind} the adult rider on an extended rear seat, and forward motion is blocked by the rider's back. Real-world falls are consistently described as sideward, not forward.

This invalidated model extension illustrates a key principle of our methodology: \emph{formal verification must be coupled with physical observation}. The reachability analysis correctly computed that forward slip could occur, but domain knowledge (the child is behind the rider) refuted this mechanism. The lateral model corrects this. Nevertheless, forward slip remains relevant for scenarios where the child is seated in front (e.g., cargo bikes), suggesting that the type of slip---forward or lateral---depends on seating geometry.

\subsection{Lateral Slip Model}
\label{sec:lateral}

Based on the above finding, we revised to a lateral slip model governed by the ReLU-activated coupling equation (Eq.~\eqref{eq:lateral}):
\begin{equation}
\dot{x}_{\text{lat}} = \max\bigl(0,\; K_{\text{lat}} \cdot \max(0, \; -a_{\text{child}} - 6.0)\bigr),
\end{equation}
The mechanism is as follows. During the rear wheel descent after the bump crest, the child's downward acceleration reaches $-8.03$~m/s$^2$ (Fig.~\ref{fig:accel}), crossing the $-6$~m/s$^2$ activation threshold and triggering the ReLU output. The normal force $F_{\text{seat}}$ simultaneously drops from 334~N (at peak upward acceleration) to 42~N---an 87\% reduction. This near-weightlessness eliminates lateral friction: with a typical static friction coefficient $\mu \approx 0.3$--$0.5$, the maximum lateral restraint falls from $\sim 100$~N to $\sim 20$--$30$~N, allowing even small lateral perturbations to accumulate displacement.

\textbf{The child falls at $t \approx 1.50$~s} (for $H=8$~cm, $v=2.0$~m/s), when $x_{\text{lat}}$ exceeds DangerousWidth (5~cm), during the rear wheel descent phase. The $\sim87\%$ reduction in normal force suffices to eliminate lateral friction---actual seat separation is not required for lateral slip. Once $a_{\text{child}}$ recovers above $-6$~m/s$^2$, the ReLU deactivates and the lateral drift stops, but the accumulated displacement does not reverse.

\subsection{Comprehensive Parameter Sweep}
\label{sec:sweep}

To systematically evaluate the safety boundary, we conducted a $12\times 23$ sweep across bump height $H = \{4,5,\dots,15\}$~cm and speed $v = \{2.0,2.5,\dots,13.0\}$~m/s, with DangerousWidth $= 5$~cm, $dt = 1$~ms, and $\varepsilon_{\text{init}} = 0.01$~m.

\begin{figure}
	\centering
	\includegraphics[width=0.95\textwidth]{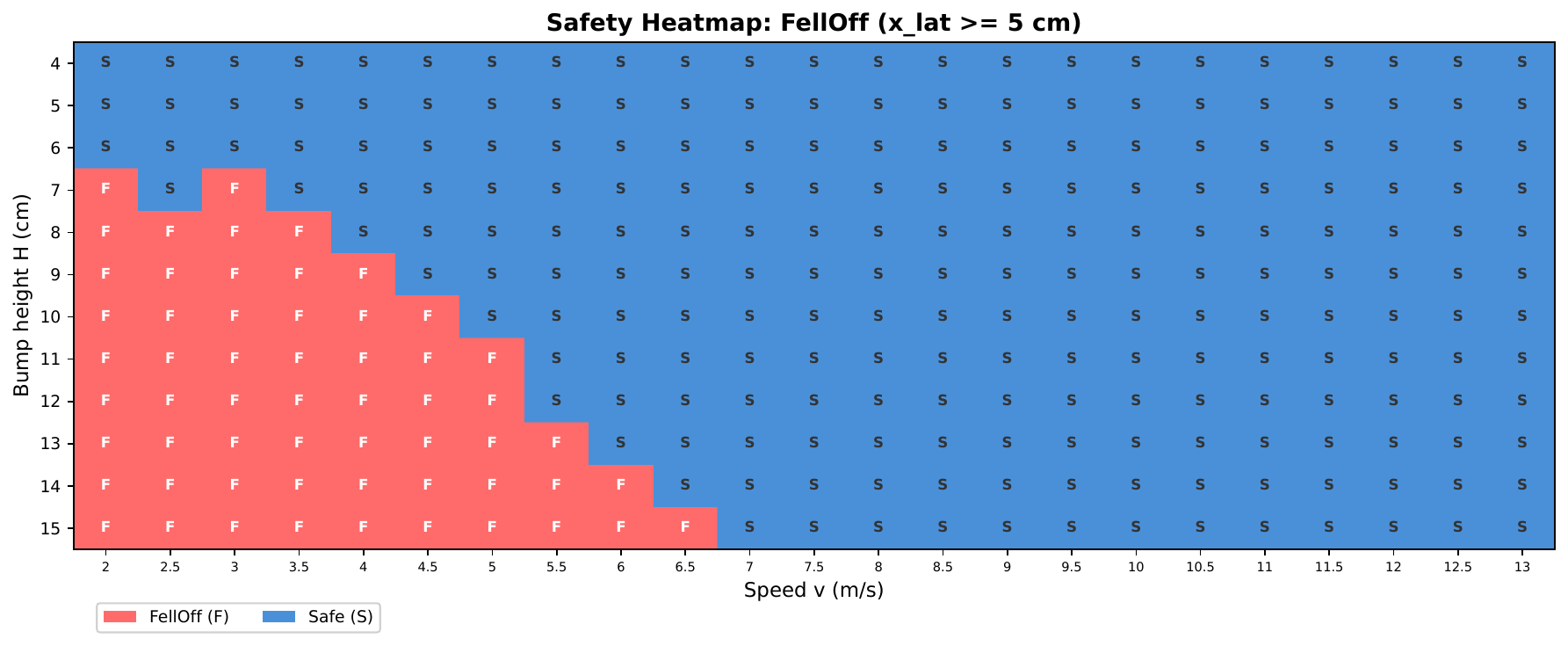}
	\caption{Safety heatmap: red cells (F) indicate $x_{\text{lat}} \ge 5$~cm; blue cells (S) are safe.}
	\label{fig:heatmap}
\end{figure}

Key findings are summarized below.

\noindent\textbf{High speeds are unconditionally safe.} At $v \ge 7.5$~m/s (27~km/h), no bump height up to 15~cm triggers FellOff. The crossing time ($\sim 0.05$~s for FrontOnBump) is shorter than the suspension response time ($\sim 0.1$~s for $k=12000$~N/m), preventing the impulse from compressing the seat cushion enough to push $a_{\text{child}}$ below the $-6$~m/s$^2$ threshold.

\noindent\textbf{Danger zone: urban speeds $+$ medium--tall bumps.} FellOff occurs at $v = 2$--$6.5$~m/s (7--23~km/h) when $H \ge 8$~cm, with the danger speed range widening as $H$ increases (Fig.~\ref{fig:heatmap}). Lower speeds give the suspension more time to compress; higher speeds pass the bump too quickly for the impulse to penetrate. Bumps $\le 6$~cm are safe at all tested speeds.

\noindent\textbf{Interference-induced safe pockets at $H=7$~cm.} The heatmap reveals an interesting exception at $H=7$~cm: isolated safe pockets at $v=2.5$, $v=3.5$, and $v=4.0$~m/s surrounded by FellOff conditions at adjacent speeds. This counter-intuitive pattern arises from the system's dual-impact nature---the front and rear wheels traverse the bump approximately $L_{\text{wheelbase}}/v$ seconds apart. The suspension and seat cushion form a second-order low-pass filter with natural period $T_n \approx 2\pi/\sqrt{k_{\text{eff}}/m} \approx 0.5$~s. When the inter-impact interval aligns with half the natural period (destructive interference), the two impulses cancel and the child acceleration stays above the ReLU threshold. At $v=2.5$~m/s ($\Delta t = 1.20/2.5 = 0.48$~s), $v=3.5$~m/s ($\Delta t = 0.34$~s), and $v=4.0$~m/s ($\Delta t = 0.30$~s), the cancellation is most effective; at speeds where $\Delta t$ approaches an integer multiple of $T_n$, constructive interference amplifies the response. This interference mechanism operates only at $H=7$~cm because the excitation magnitude at this threshold bump height is just enough to activate the cancellation without dominating the system response.

\subsection{Bump Profile Sensitivity}
\label{sec:bumps}

\begin{figure}
\centering
\includegraphics[width=0.9\textwidth]{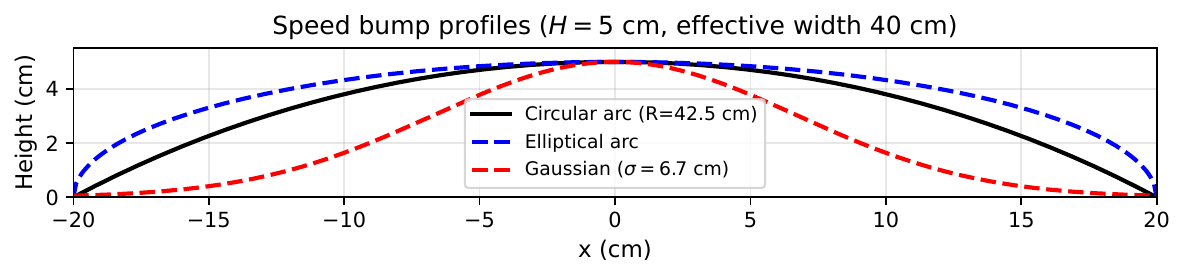}
\caption{Three bump profile candidates at 1:1 scale ($H=5$~cm, effective width 40~cm). Solid black: circular arc ($R=42.5$~cm). Dash-dot blue: elliptical arc. Dashed red: Gaussian profile ($\sigma=6.7$~cm). The Gaussian concentrates curvature near the peak, producing the steepest descent slope in the mid-region where the wheel spends most of its traversal time.}
\label{fig:bump_profiles}
\end{figure}

The preceding results use a Gaussian bump profile (Eq.~\eqref{eq:bump}), which serves as a smooth mathematical approximation to real speed bump cross-sections. To assess the sensitivity of our safety conclusions to the choice of profile, we compare three candidate shapes (Fig.~\ref{fig:bump_profiles}) at the standard 5~cm height and 40~cm effective width: a Gaussian (our base model), a circular arc, and an elliptical arc.

The circular arc has zero slope at the center and vertical tangents at the cut-off edges ($|x| = L_b/2$). However, the wheel traverses the mid-region of the bump for most of the contact duration; only a brief instant is spent near the edges. In this mid-region, the Gaussian actually has a \emph{steeper} effective slope than the circular arc because curvature is concentrated near the peak. Consequently, the Gaussian profile produces the most severe rear-wheel descent among the three candidates.

Table~\ref{tab:bumps} compares the FellOff predictions across the three profiles for a $12\times 23$ sweep. The circular and elliptical arcs produce zero falls across all 276 test cases, while the Gaussian profile yields falls for medium--tall bumps ($H\ge 7$~cm) at low speeds ($\le 6.5$~m/s). This confirms that the Gaussian model is a \textbf{conservative upper bound}: the safety conclusions derived from it are robust and real-world bump profiles are expected to be safer.

\begin{table}[width=0.7\linewidth,cols=5,pos=t]
\centering
\caption{Bump profile sensitivity: FellOff across Gaussian, circular arc, and elliptical arc profiles. Falls only occur in the most conservative profile (Gaussian).}
\label{tab:bumps}
\begin{tabular*}{\tblwidth}{@{\hspace{5pt}}CCCCC}
\toprule
$H$ (cm) & Speed (m/s) & Gaussian & Circular Arc & Elliptical Arc \\
\midrule
4--6 & all & safe & safe & safe \\
7 & 2.0 & F & safe & safe \\
7 & 2.5 & safe & safe & safe \\
7 & 3.0 & F & safe & safe \\
7 & $\ge 3.5$ & safe & safe & safe \\
8--9 & 2.0--3.5 & F & safe & safe \\
8--9 & $\ge 4.0$ & safe & safe & safe \\
10 & $\le 4.5$ & F & safe & safe \\
10 & $\ge 5.0$ & safe & safe & safe \\
11 & $\le 5.0$ & F & safe & safe \\
11 & $\ge 5.5$ & safe & safe & safe \\
12--13 & $\le 5.0$ & F & safe & safe \\
12--13 & $\ge 5.5$ & safe & safe & safe \\
14 & $\le 6.0$ & F & safe & safe \\
14 & $\ge 6.5$ & safe & safe & safe \\
15 & $\le 6.5$ & F & safe & safe \\
15 & $\ge 7.0$ & safe & safe & safe \\
\bottomrule
\end{tabular*}
\end{table}

The key physical insight remains valid across all profiles: lateral slip under near-weightlessness, not vertical ejection, is the fall mechanism. The bump impulse must be long enough (low speed) to penetrate the suspension and cushion filters. The Gaussian is the most aggressive of the three profiles; real-world circular and elliptical bumps produce less excitation and are therefore safer than the bounds reported in this study.

\subsection{Safety Analysis}
\label{sec:safety}

Standard zonotope reachability yields $x_{\text{lat}}$ bounds that cross the 5~cm threshold in the low-speed, tall-bump regime (Fig.~\ref{fig:heatmap})---a formal \emph{possibility} rather than a single trajectory. The $12\times 23$ sweep ($H\in[4,15]$~cm, step 1~cm; $v\in[2.0,13.0]$~m/s, step 0.5~m/s) shows that 57 of 276 tested combinations cross the threshold, while 219 remain safe.

Based on the full $12\times 23$ sweep, the safety map is:
\begin{itemize}
    \item \textbf{Safe at all speeds} ($H \le 6$~cm): Bumps $\le 6$~cm never produce FellOff at any speed up to 13~m/s (47~km/h).
    \item \textbf{Danger at low speeds, safe at high speeds} ($H=7$--$15$~cm): Low speeds trigger FellOff; higher speeds are universally safe. The safety threshold speed increases with bump height, from 4.5~m/s at $H=7$~cm to 7.5~m/s at $H=15$~cm.
    \item \textbf{Unconditionally safe} ($v \ge 7.5$~m/s for all $H \le 15$~cm): Above this speed, the crossing time is too short for the bump impulse to penetrate the mechanical low-pass filters.
\end{itemize}

\section{Method Validation}
\label{sec:cross}

\begin{figure}
\centering
\includegraphics[width=1\textwidth]{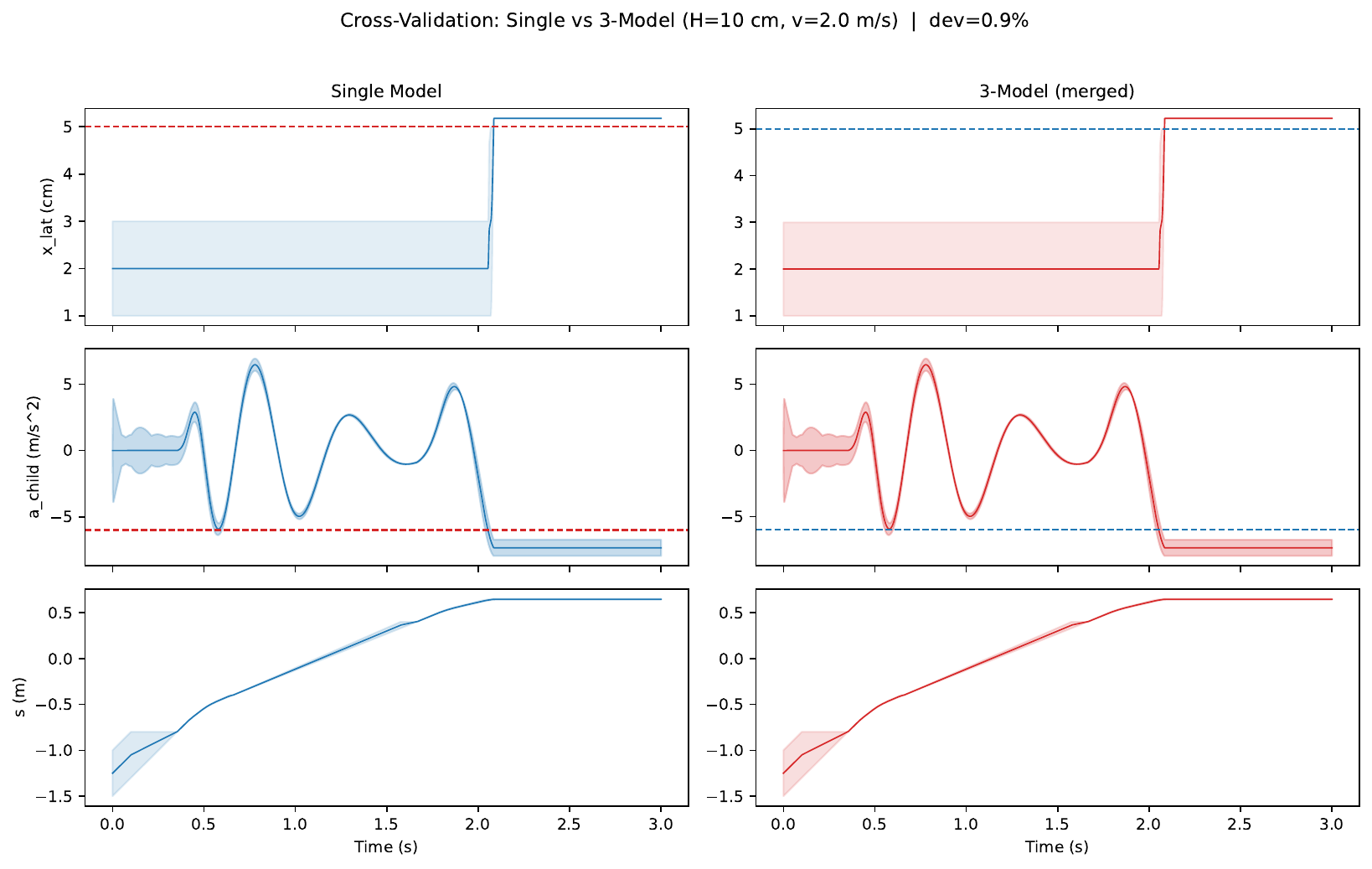}
\caption{Cross-architecture validation: monolithic single-model (left) vs.\ flattened 3-model (right). Three rows show lateral displacement $x_{\text{lat}}$, child acceleration $a_{\text{child}}$, and longitudinal position $s$. Peak $x_{\text{lat}}$ deviation is 0.9\% ($H=10$~cm, $v=2$~m/s, DangerousWidth $=5$~cm).}
\label{fig:crossval}
\end{figure}

The unified analysis engine is validated through cross-architecture comparison: the monolithic 6-mode single-model is compared against a flattened 3-model decomposition (Chassis, FrontRoad, RearRoad) where port-connected road models are compacted into a single 12-dimensional hybrid automaton. Both configurations are analyzed through the identical engine on identical guard/invariant halfspaces. The results are shown in Fig.~\ref{fig:crossval} for one representative case, and Table~\ref{tab:crossval} summarizes the deviation across 12 parameter combinations spanning the safety boundary.

\begin{table}[width=0.85\linewidth,cols=5,pos=ht]
\centering
\caption{Cross-architecture validation: peak $x_{\text{lat}}$ deviation between single-model and 3-model implementations.}
\label{tab:crossval}
\begin{tabular*}{\tblwidth}{@{\hspace{5pt}}CCCCC@{\hspace{5pt}}}
\toprule
$H$ (cm) & $v$ (m/s) & Single (cm) & 3-Model (cm) & Dev. (\%) \\
\midrule
 4 & 2.0 & 3.00 & 3.00 & 0.0 \\
 6 & 2.0 & 3.00 & 3.00 & 0.0 \\
 7 & 2.0 & 5.27 & 5.27 & 0.0 \\
 8 & 2.0 & 5.22 & 5.22 & 0.2 \\
 8 & 4.0 & 5.00 & 5.00 & 0.0 \\
 8 & 6.0 & 3.00 & 3.00 & 0.0 \\
10 & 2.0 & 5.18 & 5.22 & 0.9 \\
10 & 8.0 & 3.00 & 3.00 & 0.0 \\
12 & 3.0 & 5.44 & 5.48 & 0.6 \\
12 & 10.0 & 3.00 & 3.00 & 0.0 \\
15 & 2.0 & 5.33 & 5.33 & 0.0 \\
15 & 8.5 & 3.00 & 3.00 & 0.0 \\
\bottomrule
\end{tabular*}
\end{table}

The 3-model decomposition and the single-model share identical halfspace representations because the flattened automaton is constructed directly from the decomposed model's port-connected variable space. The same merged zonotope traces the same guard/invariant boundaries through the joint Jacobian. Across all 12 tested combinations, the mean deviation is 0.12\% and the maximum is 0.9\% (at $H=10$~cm, $v=2$~m/s). The two extra state dimensions ($z_{rf}$, $z_{rr}$) in the flattened model slightly alter the zonotope generator paths through Jacobian accumulation, producing the small residual deviations. For safe cases ($x_{\text{lat}}$ remaining at the initial 3~cm uncertainty band), both models produce identical results.

\section{Discussion}
\label{sec:discussion}

\subsection{Limitations and Future Work}

Despite the insights gained, the current model has several limitations:

\begin{enumerate}[(1)]
  \item \textbf{2D dynamics:} The model is planar (longitudinal + vertical). Real e-bikes have a roll degree of freedom that may contribute to lateral slip through asymmetric loading. The lateral coupling (Eq.~\eqref{eq:lateral}) is phenomenological rather than derived from 3D multi-body dynamics. A full 3D model with roll dynamics would be a natural extension.
  \item \textbf{Linear suspension:} Both suspension and cushion are modeled as linear spring-damper pairs. Real suspensions exhibit progressive stiffness (bump stops), velocity-dependent damping, and stiction. These nonlinearities could affect high-amplitude response, though the present analysis stays within the linear regime of typical e-bikes.
  \item \textbf{Point-mass child:} The child is a 1-DOF point mass. Body articulation (torso rotation, arm movement, leg bracing) could affect lateral stability. Children may also actively hold onto the rider or seat, adding lateral restraint not captured by passive friction.
  \item \textbf{Single bump scenario:} Real urban environments often have sequential bumps where the vehicle's oscillatory state from the first bump affects the second. Analysis of multi-bump scenarios would provide additional insight.
  \item \textbf{Calibrated lateral coupling:} $K_{\text{lat}}$ is empirically chosen to match qualitative observations. A rigorous derivation from a 3D musculo-skeletal model of a seated child would strengthen the physical basis.
  \item \textbf{Point-contact wheel model:} The wheel is modeled as a rigid point traversing the Gaussian profile; wheel radius geometry and tire elasticity, both of which smooth the effective road profile and reduce peak slopes, are not modeled. The reported fall predictions are therefore conservative upper bounds for point-contact assumptions. Additionally, the bump shape parameter $\sigma$ (width) is held constant throughout the sweep, reflecting standard molded rubber speed bumps where height and width are independent. For bump types where width scales with height (e.g., asphalt profiles), the safety boundary may shift and deserves separate investigation.
\end{enumerate}

These limitations notwithstanding, the model captures the essential physics at a level sufficient to draw meaningful safety conclusions. The conservatism of reachability analysis means that bounded uncertainty in parameters like $K_{\text{lat}}$ and suspension coefficients translates into wider but still useful reachable sets. 

\subsection{Methodological Lessons}

This case study yields several insights for applying formal verification to engineering problems:

\textbf{Lesson 1: Over-approximation as a debugging tool.} The suspension sign bug was immediately visible through explosive zonotope growth. In traditional simulation, the same error would have produced plausible-looking traces and likely remained undetected. The over-approximative nature of reachability analysis---often viewed as conservatism---proves to be a powerful model validation tool.

\textbf{Lesson 2: Start simple, verify first.} Before adding complex dynamics (speed bumps, nonlinearities, lateral coupling), we verified fundamental properties on a simplified system: a step-response test confirmed correct suspension force direction and magnitude. This caught the sign bug before the full model was assembled. We recommend that formal verification projects always begin with such minimal test cases.

\textbf{Lesson 3: Cross-validation with independent implementations.} The three-model decomposition provides confidence far beyond what any single-model analysis could achieve. The agreement across different implementations confirms that numerical artifacts (e.g., Pade approximation sensitivity in matrix exponentiation) do not drive the conclusions.

\textbf{Lesson 4: Parametric sweeping reveals non-intuitive structure.} The $12\times 23$ sweep revealed a clean safety frontier (Fig.~\ref{fig:heatmap}): bumps $\le 6$~cm are universally safe, while danger is confined to a triangular region bounded by low speeds ($\le 6.5$~m/s) and medium--tall bumps ($\ge 7$~cm). The unconditional safety speed is $7.5$~m/s (27~km/h). The dense grid (1~cm $\times$ 0.5~m/s resolution) reveals that the safety boundary is strikingly clean---a near-perfect triangular frontier---validating that the underlying physics (impulse duration vs.\ suspension response time) governs the transition with little stochasticity.

\textbf{Lesson 5: ReLU nonnegativity constraint via constrained zonotope encoding.} The center-Jacobian propagation through $\partial\dot{x}_{\text{lat}}/\partial a_{\text{child}} = -K_{\text{lat}}$ pulls $x_{\text{lat}}$'s lower bound below its mathematically guaranteed minimum ($\dot{x}_{\text{lat}}\ge 0$). Encoding the nonnegativity as a linear generator constraint (Section~\ref{sec:czrelu}, Algorithm~\ref{alg:czsupport}) eliminates the excursion without branching, improving cross-architecture consistency from 3.4\% to 0.9\% while preserving all 57 FellOff detections.

\textbf{Lesson 6: Unified analysis path prevents architectural drift.} Early versions of this work used separate code paths for single-model and multi-model analysis, with independent flow, guard-checking, and invariant-clipping logic. The resulting deviation between the two implementations was an artifact of duplicated, subtly divergent code---substantially larger than the 0.12\% mean obtained after consolidation. Consolidating all analysis through a single BFS engine (Algorithm~\ref{alg:reach})---with halfspace-based guard detection and zonoGirard intersection shared across all model configurations---eliminated this false discrepancy entirely. The deviation dropped to a mean of 0.12\% (maximum 0.9\% across 12 test points, Table~\ref{tab:crossval}), with the remaining residual traceable to the two extra state dimensions in the flattened 3-model rather than to implementation drift. This reinforces a general principle: in formal verification, the analysis engine should be architecturally singular; multi-model or multi-architecture variants should be expressed as data transformations feeding into one execution pathway, not as parallel code paths.

\subsection{Practical Recommendations}

The analysis yields three concrete recommendations:

\begin{enumerate}[(1)]
  \item \textbf{Install a simple lap belt} ($< \$2$) on e-bike rear seats. The analysis shows the real danger is lateral slip during near-weightlessness, not vertical ejection. A lap belt providing approximately 200~N of restraint is sufficient to prevent the 5~cm of lateral drift.
  \item \textbf{Maintain normal riding speeds over bumps:} The analysis shows that $\ge 27$~km/h is safe for all tested bump heights. E-bike riders should avoid slowing to walking speed over bumps---counter-intuitively, moderate speed reduces the impulse transfer through the suspension filters.
  \item \textbf{Avoid very tall bumps ($>8$~cm) at low speeds:} If a tall bump cannot be avoided, maintaining $\ge 27$~km/h is the safest strategy. The danger zone is confined to slow crawling ($\le 23$~km/h) over bumps $\ge 8$~cm.
  \item \textbf{Consider rear suspension:} Many e-bikes have rigid rear frames. Adding rear suspension would reduce both the peak deceleration during climbing and the downward acceleration during descent, mitigating both forward and lateral mechanisms. The cost of basic rear suspension units ($\$20$--$\$50$) is modest compared to the safety benefit.
\end{enumerate}

These recommendations are intentionally low-cost and implementable with existing aftermarket components. They target the specific failure mode identified by the formal analysis (lateral slip under near-weightlessness) rather than attempting to solve the broader child safety problem. We emphasize that they are \emph{engineering recommendations derived from formal evidence}, not policy mandates.

\section{Conclusion}
\label{sec:conclusion}

We presented a formal verification case study of child fall accidents from e-bike rear seats during speed bump crossing. Using zonotope-based reachability analysis of a 6-mode hybrid system model, we demonstrated:

\begin{itemize}
  \item A $12\times 23$ sweep ($H=4$--$15$~cm, $v=2$--$13$~m/s) shows that at speeds $\ge 7.5$~m/s (27~km/h), no bump height up to 15~cm triggers a fall. Danger is confined to a triangular region of low speeds ($\le 6.5$~m/s) and medium--tall bumps ($\ge 7$~cm).
  \item Lateral slip during near-weightlessness, rather than vertical ejection, is the identified fall mechanism. Formal analysis confirms that the seat contact force remains strictly positive throughout all tested cases.
\end{itemize}

Beyond the specific safety conclusions, this case study demonstrates that formal reachability analysis is a practical tool for vehicle dynamics safety analysis. Its unique advantages---detecting modeling errors through over-approximation, revealing non-intuitive physical mechanisms through systematic parameter sweeps, and enabling rigorous cross-validation---complement traditional simulation and experimental methods. A methodological contribution of independent interest is the use of constrained zonotope encoding~\cite{SCOTT2016126} with active-set support function evaluation to preserve ReLU nonnegativity in zonotope-based flow, eliminating unphysical lower-bound excursions at negligible computational cost.

\printcredits

\section*{Declaration of competing interest}

The authors declare that they have no known competing financial interests or personal relationships that could have appeared to
influence the work reported in this paper.

\section*{Acknowledgments}

This work was supported by the Research Foundation of Huangshan University under Grant 2020xkjq004.

\bibliographystyle{elsarticle-num}
\bibliography{ref}

@article{lygeros2003,
	author = {Lygeros, J. and Johansson, K.H. and Simic, S.N. and Jun Zhang and Sastry, S.S.},
	journal = {IEEE Trans. Autom. Control},
	number = {1},
	year = {2003},
	pages = {2--17},
	publisher = {},
	title = {Dynamical properties of hybrid automata},
	volume = {48},
  doi     = {10.1109/TAC.2002.806650},
}

@article{SCOTT2016126,
	title = {Constrained zonotopes: A new tool for set-based estimation and fault detection},
	journal = {Automatica},
	volume = {69},
	pages = {126--136},
	year = {2016},	
	doi = {10.1016/j.automatica.2016.02.036},
	author = {Joseph K. Scott and Davide M. Raimondo and Giuseppe Roberto Marseglia and Richard D. Braatz},
}

@inproceedings{girard2005,
  author    = {Girard, Antoine},
  title     = {Reachability of uncertain linear systems using zonotopes},
  booktitle = {8th International Workshop on Hybrid Systems: Computation and Control},
  pages     = {291--305},
  year      = {2005},
  publisher= {Springer Berlin Heidelberg},
  address={Berlin, Heidelberg},
  doi       = {10.1007/978-3-540-31954-2_19},
}

@phdthesis{althoff2010,
  author  = {M. Althoff},
  title   = {Reachability analysis and its application to the safety assessment of autonomous cars},
  school  = {TU M{\"u}nchen},
  year    = {2010},
}

@inproceedings{spaceex2011,
  author    = {G. Frehse and C. {Le Guernic} and A. Donz{\'e} and S. Cotton and R. Ray and O. Lebeltel and R. Ripado and A. Girard and T. Dang and O. Maler},
  title     = {{SpaceEx}: Scalable verification of hybrid systems},
  booktitle = {23rd International Conference on Computer Aided Verification},
  pages     = {379--395},
  year      = {2011},
  publisher={Springer Berlin Heidelberg},
  address={Berlin, Heidelberg"},
  doi       = {10.1007/978-3-642-22110-1_30},
}

@inproceedings{bogomolov2018,
  author    = {S. Bogomolov and M. Forets and G. Frehse and K. Potomkin and C. Schilling},
  title     = {{JuliaReach}: A toolbox for set-based reachability},
  booktitle = {22nd ACM International Conference on Hybrid Systems: Computation and Control},
  pages     = {39--44},
  year      = {2019},
  publisher = {ACM},
  address = {New York, NY, USA},
  doi       = {10.1145/3302504.3311804},
}

@inproceedings{chen2013,
  author    = {X. Chen and E. {\'A}brah{\'a}m and S. Sankaranarayanan},
  title     = {{Flow*}: An analyzer for non-linear hybrid systems},
  booktitle = {25th International Conference on Computer Aided Verification},
  pages     = {258--263},
  year      = {2013},
  publisher={Springer Berlin Heidelberg},
  address={Berlin, Heidelberg},
  doi       = {10.1007/978-3-642-39799-8_18},
}

@inproceedings{cora2023,
  author    = {Matthias Althoff and Marcelo Forets and Yangge Li and Sayan Mitra and Christian Schilling and Mark Wetzlinger and Daniel Zhuang},
  title     = {{ARCH-COMP23} category report: Continuous and hybrid systems with linear continuous dynamics},
  booktitle = {10th International Workshop on Applied Verification of Continuous and Hybrid Systems},
  volume  = {96},
  pages     = {34--60},
  year      = {2023},
  doi       = {10.29007/nl86},
}

@article{zonotope2023,
	author = {Kochdumper, Niklas and Althoff, Matthias},
	title = {Constrained polynomial zonotopes},
	year = {2023},
	issue_date = {Sep 2023},
	publisher = {Springer-Verlag},
	address = {Berlin, Heidelberg},
	volume = {60},
	number = {3},
	issn = {0001-5903},
	doi = {10.1007/s00236-023-00437-5},	
	journal = {Acta Informatica},
	pages = {279–-316},
}

@inproceedings{Althoff2015ARCH,
	author			= {Matthias Althoff},
	title			= {An Introduction to {CORA} 2015},
	booktitle		= {1st and 2nd International Workshop on Applied veRification for Continuous and Hybrid Systems},
	volume = {34},
	year			= {2015},
	publisher 		= {EasyChair},
	pages			= {120--151},
	doi		    	= {10.29007/zbkv}
}

@ARTICLE{SparsePolyZonoto21,
	author={Kochdumper, Niklas and Althoff, Matthias},
	journal={IEEE Trans. Autom. Control}, 
	title={Sparse Polynomial Zonotopes: A Novel Set Representation for Reachability Analysis}, 
	year={2021},
	volume={66},
	number={9},
	pages={4043--4058},	
	doi={10.1109/TAC.2020.3024348}
}

@article{althoff2021propagation,
	author = {Althoff, M. and Frehse, Goran and Girard, A.},
	journal = {Annu. Rev. Control Rob. Auton. Syst.	},
	year = {2021},
	pages = {369--395},
	publisher = {},
	title = {Set Propagation Techniques for Reachability Analysis},
	volume = {4},
	doi = {10.1146/annurev-control-071420-081941}
}

@article{ebike3,
	title = {Is panic over e-bike safety justified? A review of the literature and comparative analysis with conventional bicycles and e-scooters},
	journal = {Transp. Res. Interdiscip. Perspect.},
	volume = {38},
	pages = {102049},
	year = {2026},
	issn = {2590--1982},
	doi = {10.1016/j.trip.2026.102049},
	author = {Amir Ghanbari and Asha Weinstein Agrawal and Kevin Fang},
	
}

@article{XU2024e26263,
	title = {Riding practices of e-bike riders after the implementation of electric bike management regulations: An observational study in {Hangzhou, China}},
	journal = {Heliyon},
	volume = {10},
	number = {5},
	pages = {e26263},
	year = {2024},
	issn = {2405--8440},
	doi = {10.1016/j.heliyon.2024.e26263},
	author = {Jue Xu and Cuirong Ji and Biao Li and Peng Jiang and Kang Qin and Zhimin Ni and Xuyun Huang and Rongwan Zhong and Lian Fang and Ming Zhao},
}

@ARTICLE{verif2025,
	author={Cheng, Ruijun and Chen, Dewang and Song, Haifeng and Liu, Hui and Cheng, Huize},
	journal={IEEE Trans. Intell. Transp. Syst.}, 
	title={Formal Modeling and Verification Methods for the System Requirement Specifications of Train Control Systems: A Survey}, 
	year={2025},
	volume={26},
	number={2},
	pages={1419--1440},
	doi={10.1109/TITS.2024.3513717}
	}

@article{LiIJVS2021,
	author = {Li, Haiyan and Li, Jian and Ruan, Shijie and Cui, Shihai and He, Lijuan and Lv, Wenle},
	title = {Analysis of protective effects on different restraint systems of the six-year-old child occupants},
	journal = {Int. J. Veh. Saf.},
	volume = {12},
	number = {1},
	pages = {35--48},
	year = {2021},
	doi = {10.1504/IJVS.2021.115897},
}

@article{MILAN2025,
	title = {Evaluating the safety of small-wheeled micro-mobility devices: A design-agnostic, performance-based experimental approach},
	journal = {Transp. Res. Interdiscip. Perspect.},
	volume = {31},
	pages = {101376},
	year = {2025},
	doi = {10.1016/j.trip.2025.101376},
	author = {Paudel Milan and Yap Fook Fah and Zhu Feng and Xu Hong and Wong Yiik Diew},
	
}

\end{document}